# Modeling hydrogen isotope retention in irradiated tungsten with trapping states and size-resolved vacancy cluster populations

Makoto I. Kobayashi[1,2], Teruya Tanaka[1], Yosuke Harashima[3], Masanori Hara[4], Seiki Saito[5], Takuji Oda[6], Yasuhisa Oya[7], Takeo Hoshi[1,2]

[1] National Institute for Fusion Science, National Institutes of Natural Sciences, 322-6 Oroshi, Toki, Gifu 509-5292, Japan

[2] The Graduate University for Advanced Studies, SOKENDAI, 322-6 Oroshi, Toki, Gifu 509-5292, Japan

[3] Nara Institute of Science and Technology, NAIST, 8916-5 Takayama-cho, Ikoma, Nara 630-0192, Japan

[4] Hydrogen Isotope Research Center, University of Toyama, 3190 Gofuku, Toyama 930-8555, Japan

[5] Graduate School of Science and Engineering, Yamagata University, 4-3-16 Jonan, Yonezawa, Yamagata 992-8510, Japan

[6] Seoul National University, 1 Gwanak-ro, Gwanak-gu, Seoul 08826, Republic of Korea

[7] Shizuoka University, 836 Ohya, Suruga-ku, Shizuoka 422-8529, Japan

E-mail: kobayashi.makoto@nifs.ac.jp

# Abstract

This study presents HYPER (Hydrogen Penetration Evaluation Resolver), a model for hydrogen (H) isotope retention and release in irradiated tungsten that couples H interstitial diffusion with trapping and detrapping at monovacancies and vacancy clusters of different sizes. The model accounts for H occupancy and separately describes the H population on each class of Wigner-Seitz (WS) squares and the $H_2$ population in vacancy-cluster cores. It incorporates class-dependent adsorption energies, H-H repulsion, and chemical equilibrium among the adsorbed and molecular states. With measured void populations and post-exposure deuterium (D) depth profiles as inputs, HYPER produced thermal desorption spectroscopy (TDS) spectra in reasonable agreement with published measurements. Bayesian inference was then applied to four additional literature datasets to estimate vacancy-cluster number densities from TDS spectra. The uncertainty in the inferred number densities varied with cluster size and specimen. The comparison also suggests that D exposure temperature and thermal history may affect the ability to distinguish vacancy-cluster sizes. These applications provide a preliminary demonstration of the feasibility of using HYPER to extract information on irradiation-induced defects from hydrogen isotope release measurements.

# 1. Introduction

Tungsten (W) is a candidate plasma-facing material for fusion reactors because of its high melting point, high thermal conductivity and resistance to sputtering erosion [1]. During deuterium-tritium operation, plasma-facing components are exposed to neutron irradiation, which produces lattice defects that can trap hydrogen (H) isotopes [2]. Tritium retained in these components contributes to the reactor fuel inventory [3]. Predicting this inventory therefore requires a quantitative description of how irradiation-induced defects affect H isotope transport, trapping and release in W.

Experiments on neutron-irradiated W have demonstrated enhanced deuterium (D) retention relative to unirradiated specimens, with retention depending on the irradiation temperature and subsequent exposure conditions [2, 4, 5]. Ion-irradiation experiments have also shown changes in D retention and release behaviors with irradiation dose and temperature [5-7]. These observations indicate that the defect population produced by irradiation is an important factor governing H isotope behavior. Of particular interest are monovacancies and vacancy clusters, which provide trapping environments ranging from individual missing lattice atoms to the internal surfaces and volumes of nanometer-sized voids.

Atomistic calculations show that H binding in a monovacancy depends on the number of H atoms already trapped [8, 9]. In larger vacancy clusters, the local atomic arrangement of the inner wall provides adsorption sites with different binding energies [10]. Hou et al. related these adsorption energies to the geometry of Wigner-Seitz (WS) squares and to repulsion between adsorbed H atoms. Their model also describes $H_2$ formation in the cluster interior. In their simplified adsorption model, H occupies WS classes sequentially in order of increasing adsorption energy. They incorporated this description into object kinetic Monte Carlo simulations of D thermal desorption [11].

The sequential-filling approximation assumes that H atoms fill the WS sites sequentially, starting with the most strongly binding sites. It does not explicitly account for how temperature affects the distribution of H among different WS classes. At finite temperature, H is distributed among the WS classes according to site occupation probabilities determined by statistical thermodynamics. These probabilities depend on the adsorption energies, temperature, and H content of the cluster, allowing more weakly binding sites to be occupied even when some more strongly binding sites remain unoccupied. The extent of this redistribution depends on temperature, H loading and the energy differences between classes. Describing this redistribution during high-temperature operation and thermal transients of plasma-facing W requires determining the class occupancies together with the core $H_2$ inventory.

Thermal desorption spectroscopy (TDS) provides experimental information on H isotope release during heating. The measured spectrum reflects detrapping, diffusion, retrapping and reactions at the specimen surfaces [12, 13]. Zibrov and Schmid showed that retrapping among cavities changes the TDS response [14]. Zibrov et al. reproduced key features of D release from W containing nanometer-sized voids using a reaction-diffusion model with adsorbed D atoms on the void walls and $D_2$ molecules in the void volume. Their calculations used measured void number densities and averaged geometrical parameters, with a fitted coverage-dependent heat of chemisorption for wall adsorption [15]. These studies show the importance of coupling the states of H within defects to specimen-scale transport. A size-resolved description of coexisting monovacancies and vacancy clusters provides a basis for examining how their individual populations contribute to retention and release.

The relationship between irradiation defects and hydrogen behavior is also relevant to assessing the condition of plasma-facing components. Irradiation-induced microstructural changes affect the mechanical and thermal properties of W [16, 17], motivating efforts to characterize vacancy-cluster populations during reactor operation. Models of defect evolution provide predictions based on irradiation conditions and thermal histories [18]. Measurements of defect size distributions and number densities can help validate these predictions. In situ measurements have demonstrated that H isotope populations at the surface and within W can be monitored during laboratory exposure [19, 20]. These measurements suggest the possibility of using H behavior as an indirect probe of irradiation-induced defects.

If observables such as surface hydrogen isotope densities and subsurface concentration profiles can be quantitatively related to defect populations while accounting for exposure conditions and temperature, they could provide information for assessing material state. Such an approach could ultimately support assessments of component condition and inform replacement planning. Establishing a basis for this approach requires determining what information about vacancy-cluster sizes and number densities can be extracted from H retention and release measurements. TDS measurements under controlled exposure and heating conditions provide a setting for examining this question. Ma et al. [21] showed how vacancy migration and clustering during heating can alter TDS spectra in W. They treated trapped H in atomic form and neglected $H_2$ formation, although at high H loadings, nanometer-sized voids can also store molecular $H_2$ [11, 15]. Pan and Zhao [22] used Bayesian inference to estimate detrapping energies from TDS spectra. HYPER (Hydrogen Penetration Evaluation Resolver) was developed as a continuum reaction-diffusion model for H isotope retention and release in W containing monovacancies and vacancy clusters of different sizes. HYPER combines occupancy-dependent monovacancy kinetics with the WS-class energetics of vacancy clusters. For vacancy clusters, the model includes the configurational entropy of adsorbed H in the chemical potentials and determines the class-specific occupancies together with the core $H_2$ inventory at the current temperature, assuming internal chemical equilibrium. Finite rates of capture and detrapping reactions couple these trapped H populations to interstitial H diffusion and reactions at the specimen surfaces. The initial evaluation compares the predicted release rates with the TDS measurements of Zibrov et al. [15], using measured void size distributions and number densities together with post-exposure D depth profiles as inputs. The WS adsorption energies and H-H repulsion coefficient are used without adjustment to these TDS spectra.

The same model is then applied to four literature datasets for irradiated W specimens whose vacancy-cluster size distributions are not fully characterized. With the trapping-energy parameters held fixed, Bayesian inference provides joint estimates of candidate size-resolved number densities from the measured TDS spectra. The analysis examines which cluster populations can be constrained and how much uncertainty remains in the inferred number densities. These applications provide a preliminary demonstration of the feasibility of estimating vacancy-cluster size distributions from TDS spectra using the HYPER framework.

## 2. Physical model

HYPER relates cluster size to H release without fitting a detrapping energy to each TDS peak. For monovacancies, the detrapping barrier depends on the number of trapped atoms [9]. For larger clusters, the wall geometry sets the number of WS squares in each class. The class-specific single-H adsorption energies from DFT and the repulsion between adsorbed atoms determine how strongly H binds on the wall [11]. As temperature and H inventory change, equality of chemical potentials determines the occupancy of each WS class and the partition between adsorbed H and molecular $H_2$ in the core. Capture and detrapping at finite rates couple these populations to lattice diffusion and release at the specimen surfaces.

### 2.1. H transport in W containing monovacancies and vacancy clusters

HYPER treats the specimen as a one-dimensional W slab at a prescribed, spatially uniform temperature $T(t)$. Interstitial H atoms diffuse between tetrahedral interstitial sites (TISs), each surrounded by four W atoms [23]. Monovacancies and vacancy clusters capture interstitial H atoms and release H atoms back to TISs by detrapping. The front and rear specimen surfaces exchange H atoms with the specimen bulk and the external gas.

In the model equations, H denotes an atom of the hydrogen isotope under consideration, and $H_2$ denotes a molecule of the same hydrogen isotope. A monovacancy ($V_1$) contains one missing W atom. A vacancy cluster ($V_n$) contains $n$ missing W atoms. HYPER uses the monovacancy kinetics of Oda et al. for $V_1$ [9] and the model of Hou et al. for $V_n$ with $n \geq 3$ [11]. Divacancies are omitted as a modeling approximation, motivated by the near-zero or negative divacancy binding energy calculated for H-free W [24].

HYPER represents the vacancy population by a discrete set of cluster sizes. The number of missing W atoms in a single cluster is $n_g$, where $g$ is the size index and $n_g = 1$ for monovacancies. The volume of one cluster containing $n_g$ vacancies is $\Omega_g$ [$m^3$]. The equivalent spherical radius $R_g$ [m] satisfies $\Omega_g = \frac{4\pi {R_g}^3}{3}$. HYPER calculates the volume of one cluster as $n_g$ divided by the W lattice-site number density. The concentration of interstitial H atoms, $c$ [$m^{-3}$], is expressed per unit specimen volume. The balance of interstitial H atoms is

$$\frac{\partial c}{\partial t} = \frac{\partial}{\partial x}\left[D(T)\frac{\partial c}{\partial x}\right] - \sum_g \rho_g J_g + S(x,t) \tag{1}$$

In Eq. (1), $x$ [m] is depth from the front specimen surface, $t$ [s] is time and $D(T)$ [$m^2\ s^{-1}$] is the diffusivity of interstitial H atoms. The first term on the right side describes diffusion along the depth coordinate. $\rho_g$ [$m^{-3}$] is the number of clusters containing $n_g$ vacancies per unit specimen volume. The corresponding number density of missing W atoms is $n_g$ times $\rho_g$.

$J_g$ [$s^{-1}$] is the net capture rate for one cluster containing $n_g$ vacancies. Capture removes H atoms from the interstitial population, giving the minus sign in Eq. (1). Implantation adds H atoms at the rate $S$ [$m^{-3}\ s^{-1}$].

The diffusivity of interstitial H atoms is $D(T) = D_0 \exp\left(\frac{-E_{\mathrm{m}}}{k_{\mathrm{B}}T}\right)$. Gas-loading measurements of H and D in W gave a D diffusion activation energy of $0.28 \pm 0.06$ eV [25]. For D in W, HYPER uses the prefactor $D_0 = 1.50 \times 10^{-7}\ m^2\ s^{-1}$ and migration barrier $E_{\mathrm{m}} = 0.265$ eV recommended by Holzner [26]. $k_{\mathrm{B}}$ is the Boltzmann constant and $T$ [K] is the specimen temperature.

## 2.2. Adsorption on vacancy clusters and equilibrium with $H_2$

H atoms adsorb on the internal surface of a vacancy cluster. $H_2$ molecules can occupy the space inside the adsorption surface. The region available to $H_2$ molecules is called the core. For a given cluster size, temperature and total number of H atoms, HYPER calculates the number of adsorbed H atoms and the number of $H_2$ molecules in the core.

A Wigner-Seitz (WS) cell is the region closer to one lattice site than to any other lattice site [27]. A WS cell in body-centered cubic W has six square faces and eight hexagonal faces (Fig. 1a). A square face on the inner wall of a vacancy cluster is termed a WS square. Favorable H adsorption positions lie near the vertices of WS squares [11].

For clusters containing three to eight vacancies, HYPER uses the number of WS squares in each class reported by Hou [11]. For clusters containing nine or more vacancies, HYPER removes W atoms from the bcc lattice. HYPER first removes the atom at the chosen cluster center. At each following step, it removes the remaining W atom closest to that same center. The process stops when the required number of vacancies is reached. If several atoms are equally close to the center, the atom with the smallest x coordinate is removed first. If their x coordinates are also equal, the y coordinates are compared, followed by the z coordinates. For each of these larger clusters, HYPER enumerates the six square faces associated with each missing W atom and identifies shared faces by their center and orientation. Each distinct face is examined once. In the two-digit class label of Hou et al., the first digit is the number of vacant sites among the two sites above and below the square. The second digit is the number among the four surrounding in-plane sites (Fig. 1b). For each cluster size, the total number of WS squares used in the adsorption model is the sum over classes (10), (11), (12), (21) and (22). The fraction of WS squares in each class is the number of WS squares in the class divided by the total number of WS squares. Hou et al. [28] related the stability of H-free vacancy clusters to the exposed area of their WS faces. HYPER uses one prescribed geometry per cluster size.

For one cluster containing $n_g$ vacancies, $n_{\mathrm{WS},g,i}$ is the number of WS squares of class $i$. In HYPER, the adsorption capacity of class $i$ in a cluster, $N_{\mathrm{site},g,i}$ is assigned as $N_{\mathrm{site},g,i} = 2n_{\mathrm{WS},g,i}$. The fraction of class-specific adsorption states occupied by H is $\theta_{g,i}$. Hou et al. compared the estimated adsorption capacity with the number of adsorbed H atoms obtained from density functional theory (DFT) calculations, using the energy of H at a bulk TIS (0.92 eV) as the threshold for the incremental trapping energy. The DFT result showed that up to two H atoms can be trapped at each WS square of a monovacancy. HYPER adopts this ratio as the effective adsorption capacity of each WS square in all vacancy clusters.

The single-H adsorption energy $E_i$ [eV] is $E_{\mathrm{tot}}(V_n + H_i) - E_{\mathrm{tot}}(V_n) - \frac{E_{\mathrm{tot}}(\mathrm{H}_2)}{2}$. The total energies refer to the configurations indicated in parentheses. The first two terms give the energy change upon adding one H atom to a class-$i$ WS square of an empty vacancy cluster. The reference energy per H atom, half the total energy of an isolated $\mathrm{H}_2$ molecule in vacuum, is then subtracted.

A more negative adsorption energy means stronger binding of a single H atom relative to the empty cluster and $H_2$.

In one cluster containing $n_g$ vacancies, $N_{\mathrm{H,WS},g}$ is the number of H atoms adsorbed on WS squares. For the repulsion calculation, the internal surface area is approximated by the equivalent-sphere area $A_{\mathrm{WS},g} = 4\pi {R_g}^2$ [$m^2$]. The adsorption energy $E_{\mathrm{ads},g,i}$ on a class-$i$ WS square is the sum of $E_i$ and the increase $E_{\mathrm{rep},g}$ due to H-H repulsion [11]. Equations (2a) and (2b) therefore use a mean-field repulsion contribution determined by the mean adsorbed H surface density, while retaining the class-dependent single-H adsorption energies.

$$E_{\mathrm{ads},g,i} = E_i + E_{\mathrm{rep},g} \tag{2a}$$

$$E_{\mathrm{rep},g} = 7.3\, A_{\mathrm{HH}} \left( \frac{N_{\mathrm{H,WS},g}}{A_{\mathrm{WS},g}} \right)^{2.5} \tag{2b}$$

For WS classes (10), (11), (12), (21) and (22), the single-H adsorption energies used in HYPER are -0.30, -0.50, -0.60, -0.90 and -0.75 eV, respectively (Fig. 1c in Ref. [11]). The adsorption energies are used without zero-point vibrational corrections, following Hou et al. [11]. With the H-H repulsion coefficient $A_{\mathrm{HH}}$ = 3.19 eV $Å^5$, Eq. (2b) uses the surface density of adsorbed H atoms, $N_{\mathrm{H,WS},g}$ divided by $A_{\mathrm{WS},g}$, in [$Å^{-2}$] to give $E_{\mathrm{rep},g}$ in [eV].

The H-H repulsion varies as the inverse fifth power of the distance between two adsorbed H atoms. On the cluster wall, the characteristic distance between adsorbed H atoms is proportional to the inverse square root of their surface density. The contribution of H-H repulsion to the adsorption energy is therefore proportional to the surface density of adsorbed H atoms raised to the power of 5/2. The coefficient 7.3 follows from the nearest-neighbor arrangement used by Hou et al. [11].

Eq. (3a) gives the chemical potential per interstitial H atom, $\mu_{\mathrm{TIS}}$ [eV], at occupancy $u = \frac{c}{n_{\mathrm{TIS}}}$. Each W lattice site corresponds to six TISs. The TIS number density is $n_{\mathrm{TIS}} = 6n_{\mathrm{W}}$, where the W lattice-site number density is $n_{\mathrm{W}} = 6.33 \times 10^{28}$ $m^{-3}$. The ratio $\frac{u}{1-u}$ gives the number of occupied TISs per empty TIS. $k_{\mathrm{B}}T \ln\left(\frac{u}{1-u}\right)$ raises the interstitial chemical potential as TIS occupancy increases at fixed temperature.

$$\mu_{\mathrm{TIS}} = \mu_0(T) + k_{\mathrm{B}}T \ln\left(\frac{u}{1-u}\right) \tag{3a}$$

Equation (3b) expresses equilibrium between interstitial H and molecular gas of fugacity $f$ [Pa]. At equilibrium, the chemical potential per interstitial H atom equals half the chemical potential per $H_2$ molecule. The standard chemical potential per $H_2$ molecule is $\mu_{\mathrm{H_2}}^{\circ}$ at $f_0 = 10^5$ Pa.

$$\frac{\mu_{\mathrm{H}_2}}{2} = \frac{\mu^{\circ}_{\mathrm{H}_2}(T) + k_{\mathrm{B}}T \ln\left(\frac{f}{f_0}\right)}{2} = \mu_{\mathrm{TIS}} \ (equilibrium) \tag{3b}$$

Equation (3c) gives Sieverts' law for dilute interstitial H and relates the equilibrium concentration of interstitial H atoms $c_{\mathrm{eq}}$ [$\mathrm{m}^{-3}$] to the gas fugacity. $S_0$ [$\mathrm{Pa}^{-0.5}$] is the solubility prefactor and $E_{\mathrm{sol}}$ [eV] is the heat of solution.

$$\frac{c_{\mathrm{eq}}}{n_{\mathrm{W}}} = S_0 \exp\left(\frac{-E_{\mathrm{sol}}}{k_{\mathrm{B}}T}\right)\sqrt{f} \tag{3c}$$

To obtain the standard chemical potential of interstitial H $\mu_0(T)$, substitute the equilibrium occupancy $u_{\mathrm{eq}} = \frac{c_{\mathrm{eq}}}{n_{\mathrm{TIS}}}$ into Eq. (3a). In the dilute limit, $u_{\mathrm{eq}} \ll 1, \ 1 - u_{\mathrm{eq}} \approx 1$. Equation (3c) gives H atoms per W lattice site. Each W lattice site corresponds to six TISs, so dividing the number of interstitial H atoms per W lattice site by six gives the equilibrium TIS occupancy. Substituting the equilibrium TIS occupancy into Eq. (3a) and equating the result to half the molecular chemical potential in Eq. (3b) cancels the fugacity and gives

$$\mu_0(T) = \frac{\mu^{\circ}_{\mathrm{H}_2}}{2} + E_{\mathrm{sol}} + k_{\mathrm{B}}T \ln\left(\frac{6}{S_0\sqrt{f_0}}\right) \tag{3d}$$

Substituting the standard chemical potential from Eq. (3d) into Eq. (3a) gives the chemical potential per interstitial H atom at the actual TIS occupancy $u$, including during loading and heating.

Buchenauer measured deuterium permeability through W foil [29]. Permeability is proportional to the product of diffusivity and solubility [30]. The reported data for commercial W foil were fitted with the permeability activation energy fixed at 1.20 eV. Subtracting the migration barrier, 0.265 eV, gives $E_{\mathrm{sol}}$ = 0.935 eV. Dividing the fitted permeability prefactor, expressed on a D-atom basis, by $D_0$ and $n_{\mathrm{W}}$ gives $S_0 = 1.98 \times 10^{-5}\ \mathrm{Pa}^{-0.5}$.

Figure 2 is a schematic energy diagram for transfer between a TIS and a WS adsorption state at a given temperature and adsorbed H surface density. Capture requires the migration barrier $E_{\mathrm{m}}$. Detrapping requires $E_{\mathrm{m}}$ plus the binding free energy $\Delta G_{\mathrm{bind},g,i} = \mu_0(T) - E_{\mathrm{ads},g,i}$. The factors for occupied and empty sites appear explicitly in the capture and detrapping rates in Eq. (7a). Increasing the local TIS occupancy increases the supply of H for capture and reduces the fraction of empty TISs available for detrapping. At equilibrium the opposing rates balance and the chemical potentials per H atom are equal.

Two H atoms adsorbed on WS squares can form one $H_2$ molecule in the core. At internal equilibrium, the chemical potential per adsorbed H atom is the same for every WS class and equals half the chemical potential per $H_2$ molecule. For one cluster containing $n_g$ vacancies, the atom balance and equilibrium conditions are

$$N_{\mathrm{H,total},g} = N_{\mathrm{H,WS},g} + 2N_{\mathrm{H_2,core},g} \tag{4a}$$

$$N_{\mathrm{H,WS},g} = \sum\nolimits_i N_{\mathrm{site},g,i}\theta_{g,i} \tag{4b}$$

$$\mu_{\mathrm{H,WS},g,i} = E_{\mathrm{ads},g,i} + k_{\mathrm{B}}T \ln\left(\frac{\theta_{g,i}}{1-\theta_{g,i}}\right) \tag{4c}$$

$$\mu_{\mathrm{H,WS},g,i} = \frac{\mu_{\mathrm{H_2,core},g}}{2} = \frac{\mu_{\mathrm{H_2}}^{\circ}(T) + k_{\mathrm{B}}T \ln\left(\frac{f_{\mathrm{H_2,core},g}}{f_0}\right)}{2} \tag{4d}$$

In Eq. (4a), $N_{\mathrm{H,total},g}$ is the total number of H atoms in one cluster, $N_{\mathrm{H,WS},g}$ is the number of adsorbed H atoms, and $N_{\mathrm{H_2},core,g}$ is the number of core $H_2$ molecules. Each core molecule contributes two H atoms to the balance. The chemical potential per adsorbed H atom, $\mu_{\mathrm{H,WS},g,i}$, equals the adsorption energy plus the occupancy-dependent term $k_{\mathrm{B}}T \ln\left(\frac{\theta_{g,i}}{1-\theta_{g,i}}\right)$. The chemical potential per core $H_2$ molecule, $\mu_{\mathrm{H_2},core,g}$, depends on the core fugacity $f_{\mathrm{H_2},core,g}$ [Pa]. The logarithmic occupancy term represents the configurational contribution to the chemical potential of adsorbed H. HYPER assumes that redistribution among WS classes and between wall-adsorbed atoms and core molecules is rapid compared with changes driven by capture, detrapping and the imposed temperature history. Equations (4a)-(4d) and (5a)-(5c) therefore determine the internal partition at the current temperature and total H content of each cluster. Exchange with interstitial H in the surrounding lattice is treated separately through the finite capture and detrapping rates in Section 2.4.

## 2.3. Equation of state for $H_2$ in the core

The equation of state (EOS) of Joubert gives the molar volume and fugacity of nonideal $H_2$ from the same pressure-dependent Gibbs energy [31, 32]. HYPER applies the bulk $H_2$ EOS to the cluster core. The D calculations used the $D_2$ EOS coefficients [32] and the H adsorption energies reported by Hou et al. [11].

$$\frac{N_{\mathrm{A}}\Omega_{\mathrm{core},g}}{N_{\mathrm{H_2,core},g}} = \Omega_{\mathrm{m}}\left(P_{\mathrm{H_2,core},g}, T\right) \tag{5a}$$

$$\Omega_{\mathrm{m}} = \frac{R_{\mathrm{gas}}T}{P_{\mathrm{H_2,core},g}} + C_{\mathrm{EOS}} + \sum\nolimits_{j} A_j \exp\left(\frac{-P_{\mathrm{H_2,core},g}}{B_j}\right) \tag{5b}$$

$$\ln\left(\frac{f_{\mathrm{H_2,core},g}}{P_{\mathrm{H_2,core},g}}\right) = \frac{C_{\mathrm{EOS}}P_{\mathrm{H_2,core},g} + \sum_j A_j B_j \left(1 - \exp\left(\frac{-P_{\mathrm{H_2,core},g}}{B_j}\right)\right)}{R_{\mathrm{gas}}T} \tag{5c}$$

The core volume $\Omega_{\mathrm{core},g}$ [$m^3$] is the space available to all $H_2$ molecules in one cluster. HYPER subtracts a fixed distance of 1.00 Å from the equivalent cluster radius. This reduced radius determines $\Omega_{\mathrm{core},g}$. The $H_2$ molecular number density is $c_{\mathrm{H_2},core,g} = \frac{N_{\mathrm{H_2},core,g}}{\Omega_{\mathrm{core},g}}$ [$m^{-3}$]. Equation (5a) converts the molecular number density to the molar volume of $H_2$, $\Omega_{\mathrm{m}}$ [$m^3$ $mol^{-1}$], by dividing Avogadro's constant $N_{\mathrm{A}}$ [$mol^{-1}$] by the molecular number density. For a specified molecular number density, Eq. (5b) is an implicit equation for the pressure $P_{\mathrm{H_2},core,g}$ [Pa] at the given temperature. HYPER iterates on pressure until the calculated molar volume matches the target, then evaluates the fugacity at that pressure. At very low density the ideal-gas limit provides the pressure directly. $R_{\mathrm{gas}}$ [J $mol^{-1}$ $K^{-1}$] is the molar gas constant. The EOS uses coefficients $C_{\mathrm{EOS}}$ and $A_j$ [$m^3$ $mol^{-1}$] and $B_j$ [Pa] for $j$ = 1 to 5. Integration of the molar volume over pressure gives the fugacity in Eq. (5c), with the fugacity-to-pressure ratio approaching one at low pressure. In this application of the bulk EOS, confinement enters through the prescribed core volume. For the smallest clusters, this remains an approximation because molecule-wall interactions and the discrete molecular configurations in the core are not explicitly resolved.

## 2.4. Capture and detrapping of interstitial H atoms

Let $m$ be the number of H atoms trapped in one monovacancy. The probability of a monovacancy containing exactly $m$ H atoms is $q_m$. HYPER allows occupancies from zero to twelve, and the sum of the thirteen probabilities is one. Capture adds one H atom and detrapping removes one. $F_m$ [$s^{-1}$] is the net transition rate from occupancy $m$ to $m + 1$.

$$F_m = k_{\mathrm{cap,V1}}\psi_g q_m - k_{\mathrm{det},m}\left(1 - \psi_g\right)q_{m+1} \quad m = 0, \ldots, 11 \tag{6a}$$

$$\frac{dq_m}{dt} = F_{m-1} - F_m \quad F_{-1} = F_{12} = 0 \tag{6b}$$

$$N_{\mathrm{H,V1}} = \sum_{m=0}^{12} m q_m \tag{6c}$$

$$J_{\mathrm{V1}} = \sum_{m=0}^{11} F_m \tag{6d}$$

$$k_{\mathrm{cap,V1}} = 24\nu_{\mathrm{V1}} \exp\left(\frac{-E_{\mathrm{m}}}{k_{\mathrm{B}}T}\right) \tag{6e}$$

$$k_{\mathrm{det},m} = (m+1)\nu_{\mathrm{V1}} \exp\left(\frac{-\left(B_{m+1} + \mu_0(T) - E_{\mathrm{TIS,ref}}\right)}{k_{\mathrm{B}}T}\right) \tag{6f}$$

$k_{\mathrm{cap,V1}}$ and $k_{\mathrm{det},m}$ [$s^{-1}$] are the monovacancy capture and detrapping rate coefficients. $\psi_g$ is the TIS occupancy immediately outside the monovacancy. Capture requires an H atom at one of the 24 neighboring TISs. Detrapping requires an empty TIS and can release any of the $m + 1$ trapped H atoms. $N_{\mathrm{H,V1}}$ is the mean number of trapped H atoms per monovacancy, and $J_{\mathrm{V1}}$ [$s^{-1}$] is the net capture rate per monovacancy. The first detrapping barrier in Table 1 was taken from the text of Oda et al. [9]. The values for occupancies 2-12 were read from the Ohsawa curve in Fig. 4 of Ref. [9] to a precision of about 0.01 eV. In that work, the binding energy for removing one H atom to a bulk TIS was obtained from the difference between the zero-point-energy-corrected total binding energies at successive monovacancy occupancies reported by Ohsawa et al. [33]. A lattice migration barrier of 0.25 eV was then added to obtain the detrapping barrier. HYPER applies the same tabulated barriers to D and uses 0.265 eV for capture in Eq. (6e). Figure 2 and Eq. (6f) use the same energy reference per H atom, one half of the total energy of an isolated $H_2$ molecule in vacuum. On this scale the reference energy of an H atom at a TIS, $E_{\mathrm{TIS,ref}}$, is 0.920 eV [11]. To apply the temperature-dependent TIS reference in Eq. (6f), HYPER subtracts $E_{\mathrm{TIS,ref}}$ from the tabulated barrier $B_m$ in Table 1 [9] for the occupied monovacancy and adds $\mu_0(T)$.

An interstitial H atom diffuses through body-centered cubic W by jumping from one TIS to a neighboring TIS. The distance per jump is $a_{\mathrm{jump}} = \frac{a_{\mathrm{W}}}{\sqrt{8}}$, where the W lattice parameter is $a_{\mathrm{W}}$ = 3.1652 Å, giving 1.12 Å. HYPER uses the diffusivity prefactor to set the attempt frequency $\nu_{\mathrm{V1}} = \frac{6D_0}{4{a_{\mathrm{jump}}}^2}$ [$s^{-1}$].

For vacancy clusters with $n \geq 3$, the capture reaction transfers an interstitial H atom to an empty WS adsorption state. The detrapping reaction transfers an adsorbed H atom to an empty TIS. The occupancies used in these rates are the internal-equilibrium values obtained from Eqs. (4a)-(4d). In Eq. (7a), $J_g$ is the net capture rate for one cluster containing $n_g$ vacancies. For each WS class,

HYPER subtracts the detrapping rate from the capture rate. The net capture rate for the cluster is the sum of the five differences.

$$J_g = \sum\nolimits_i N_{\text{site},g,i} \left( k_{\text{cap,WS}} \psi_g (1 - \theta_{g,i}) - k_{\text{det},g,i} \theta_{g,i} (1 - \psi_g) \right) \tag{7a}$$

$$k_{\text{cap,WS}} = \nu_{\text{WS}} \exp\left( \frac{-E_{\text{m}}}{k_{\text{B}} T} \right) \tag{7b}$$

$$k_{\text{det},g,i} = \nu_{\text{WS}} \exp\left( \frac{-(E_{\text{m}} + \Delta G_{\text{bind},g,i})}{k_{\text{B}} T} \right) \tag{7c}$$

$k_{\text{cap,WS}}$ and $k_{\text{det},g,i}$ [$s^{-1}$] are the capture and detrapping rate coefficients for a WS adsorption state. A common attempt frequency for all WS classes is $\nu_{\text{WS}} = 10^{13}$ $s^{-1}$. For capture, $\psi_g$ is the probability of an occupied neighboring TIS and $1 - \theta_{g,i}$ is the fraction of empty WS adsorption states. For detrapping, $\theta_{g,i}$ is the fraction of occupied WS adsorption states and $1 - \psi_g$ is the probability of an empty neighboring TIS. At equilibrium $\mu_{\text{TIS}} = \mu_{\text{H,WS},g,i}$.

At a given specimen depth, the TIS occupancy in the specimen bulk is $u_{\text{bulk}} = \frac{c}{n_{\text{TIS}}}$. Local diffusion connects $u_{\text{bulk}}$ to the TIS occupancy $\psi_g$ immediately outside a monovacancy or vacancy cluster. For an isolated sphere of radius $R_g$, the steady concentration profile varies linearly with $1/r$, where $r$ [m] is the distance from the sphere center [34]. Integration of the inward diffusive flux over the spherical surface gives the net capture rate for one cluster containing $n_g$ vacancies.

$$J_g = 4\pi R_g n_{\text{TIS}} D(T) \left( u_{\text{bulk}} - \psi_g \right) = J_{\text{cap},g} - J_{\text{rel},g} \tag{8}$$

$J_{\text{cap},g}$ and $J_{\text{rel},g}$ [$s^{-1}$] are the rates of capture and detrapping for one monovacancy or one cluster, obtained by summing the capture and detrapping terms in Eq. (6a) over monovacancy occupancies or in Eq. (7a) over WS classes. When the detrapping rate exceeds the capture rate, Eq. (8) gives a higher TIS occupancy next to the monovacancy or vacancy cluster than in the bulk. The higher local TIS occupancy increases the capture rate at the same monovacancy or vacancy cluster. Subtracting the capture rate from the detrapping rate gives the net rate at which H atoms diffuse into the bulk.

## 2.5. Reactions at the specimen surfaces

H atoms adsorbed on either specimen surface can enter the specimen bulk or desorb into the external gas. Calculations and measurements of H adsorption on W surfaces relate the surface H population to the number of exposed W atoms [35]. Calculations for W(110) and W(100) also show how H coverage affects the barriers for absorption and desorption [36]. A separate balance applies at each specimen surface.

$$\sigma_{\mathrm{s}} \frac{d\theta_{\mathrm{s}}}{dt} = J_{\mathrm{gas}} - J_{\mathrm{s \to b}} \tag{9a}$$

$$J_{\mathrm{s \to b}} = \sigma_{\mathrm{s}} [k_{\mathrm{s \to b}} \theta_{\mathrm{s}} - k_{\mathrm{b \to s}} u_{\mathrm{s}} (1 - \theta_{\mathrm{s}})] \tag{9b}$$

$\sigma_{\mathrm{s}}$ [$m^{-2}$] is the number of adsorption states per unit specimen surface area, $\theta_{\mathrm{s}}$ is the fraction of those surface adsorption states occupied by H atoms, and $u_{\mathrm{s}}$ is the TIS occupancy immediately below the specimen surface. $J_{\mathrm{gas}}$ [$m^{-2}$ $s^{-1}$] is the net H-atom flux from the gas to the specimen surface. $J_{\mathrm{s \to b}}$ [$m^{-2}$ $s^{-1}$] is the net H-atom flux from the specimen surface into the bulk. The rate coefficients $k_{\mathrm{s \to b}}$ and $k_{\mathrm{b \to s}}$ [$s^{-1}$] describe H transfer from the specimen surface to subsurface TISs and from subsurface TISs to the specimen surface, respectively.

Hodille adopted a surface adsorption site density for damaged W consistent with measurements by Markelj [37, 38]. HYPER uses the same density, $\sigma_{\mathrm{s}} = 6.9 n_{\mathrm{W}}^{\frac{2}{3}}$. Equations (10a)-(10c) give the energy barrier $E_{\mathrm{entry}}$ for an adsorbed H atom to enter the W lattice and the rate coefficients for transfer in both directions.

$$E_{\mathrm{entry}}(\theta_{\mathrm{s}}) = \left( 1.10 + \frac{0.939}{1 + \exp\left( \frac{\theta_{\mathrm{s}} - 0.232}{0.0683} \right)} \right) eV \tag{10a}$$

$$k_{\mathrm{s \to b}} = 10^{13} \exp\left( \frac{-E_{\mathrm{entry}}}{k_{\mathrm{B}} T} \right) \tag{10b}$$

$$k_{\mathrm{b \to s}} = 10^{13} \exp\left( \frac{-0.20 \; eV}{k_{\mathrm{B}} T} \right) \tag{10c}$$

Equation (10a) gives the barrier for an H atom to move from a specimen-surface adsorption state to a subsurface TIS. Equation (10b) converts the barrier to the surface-to-bulk rate coefficient. Equation (10c) gives the bulk-to-surface rate coefficient for a subsurface H atom returning to an empty surface adsorption state. Following Ref. [38], HYPER uses a barrier of 0.20 eV for H transfer from a subsurface TIS to the specimen surface and an attempt frequency of $10^{13}$ $s^{-1}$ for both transitions.

The same H atoms crossing the specimen surface must diffuse to the first cell in the specimen bulk. The distance from the specimen surface to the center of the first cell is $\delta_{\mathrm{s}}$ [m]. The difference between $u_{\mathrm{s}}$ and the TIS occupancy at the cell center, $u_{\mathrm{cell}}$, multiplied by $n_{\mathrm{TIS}}$, gives the concentration difference across the distance $\delta_{\mathrm{s}}$. Fick's law gives

$$J_{\mathrm{s}\rightarrow\mathrm{b}} = \frac{n_{\mathrm{TIS}} D(T)}{\delta_{\mathrm{s}}} (u_{\mathrm{s}} - u_{\mathrm{cell}}) \tag{11a}$$

$$u_{\mathrm{s}} = \frac{\sigma_{\mathrm{s}} k_{\mathrm{s}\rightarrow\mathrm{b}} \theta_{\mathrm{s}} + \frac{n_{\mathrm{TIS}} D(T)}{\delta_{\mathrm{s}}} u_{\mathrm{cell}}}{\sigma_{\mathrm{s}} k_{\mathrm{b}\rightarrow\mathrm{s}} (1 - \theta_{\mathrm{s}}) + \frac{n_{\mathrm{TIS}} D(T)}{\delta_{\mathrm{s}}}} \tag{11b}$$

Equating the diffusive flux in Eq. (11a) with the surface transfer flux in Eq. (9b) gives the subsurface occupancy $u_{\mathrm{s}}$ in Eq. (11b).

Equations (12a)-(12d) describe exchange with the external gas from the instantaneous specimen-surface occupancy $\theta_{\mathrm{s}}$ and temperature. The quantity $f_{\mathrm{eq,s}}$ is the fugacity of $H_2$ gas in equilibrium with the adsorbed H atoms. The net inward flux is proportional to the difference obtained by subtracting the equilibrium fugacity from the imposed gas pressure. Gas at a pressure above $f_{\mathrm{eq,s}}$ produces a net inward flux in Eq. (12c). Equal pressure and fugacity give zero net gas exchange. Equation (9a) gives the rate of change of the surface occupancy during exposure and desorption.

$$u_{\mathrm{eq,s}} = \frac{k_{\mathrm{s}\rightarrow\mathrm{b}}}{k_{\mathrm{b}\rightarrow\mathrm{s}}} \frac{\theta_{\mathrm{s}}}{1 - \theta_{\mathrm{s}}} \tag{12a}$$

$$f_{\mathrm{eq,s}} = f_0 \exp\left(\frac{2\mu_0 - \mu_{\mathrm{H_2}}^{\circ}}{k_{\mathrm{B}} T}\right) \left[\frac{u_{\mathrm{eq,s}}}{1 - u_{\mathrm{eq,s}}}\right]^2 \tag{12b}$$

$$J_{\mathrm{gas}} = \frac{(1 - \theta_{\mathrm{s}})\left(P_{\mathrm{H_2}} - f_{\mathrm{eq,s}}\right)}{\sqrt{2\pi m_{\mathrm{H_2}} k_{\mathrm{B}} T}} \tag{12c}$$

$$J_{\mathrm{des}} = \frac{(1 - \theta_{\mathrm{s}}) f_{\mathrm{eq,s}}}{\sqrt{2\pi m_{\mathrm{H_2}} k_{\mathrm{B}} T}} \tag{12d}$$

Setting the specimen-surface transfer flux in Eq. (9b) to zero gives the equilibrium TIS occupancy $u_{\mathrm{eq,s}}$ for the current $\theta_{\mathrm{s}}$. Inserting the equilibrium TIS occupancy in Eq. (3a) and applying gas-solid equilibrium in Eq. (3b) gives $f_{\mathrm{eq,s}}$. During transport, Eq. (11b) determines the actual TIS occupancy $u_{\mathrm{s}}$. In Eqs. (12c) and (12d), $P_{\mathrm{H_2}}$ [Pa] is the external gas pressure, $m_{\mathrm{H_2}}$ [kg] is the mass of one $H_2$ molecule and $J_{\mathrm{des}}$ [$\mathrm{m^{-2}\ s^{-1}}$] is the outward H-atom desorption flux. Alnot measured an initial dissociative sticking probability of about 0.5 for a 400 K molecular beam incident on clean W(100) [39]. HYPER adopts 0.5 as the sticking probability on an empty specimen surface and multiplies by the fraction of surface adsorption states available. Each adsorbed molecule supplies two H atoms, giving a factor of $2 \times 0.5$ in the atomic flux.

## 2.6. Numerical solution and Bayesian inference

HYPER is implemented in C using a finite-volume discretization in depth. The coupled transport and trapping equations are integrated with the SUNDIALS CVODE solver, using a backward differentiation formula and preconditioned GMRES [40, 41].

HYPER serves as the forward model for Bayesian inference of vacancy-cluster number densities from measured TDS spectra. When effective detrapping energies are free parameters in a TDS analysis [5, 13], the fit characterizes trap populations by their energies. Relating those populations to specific vacancy-cluster sizes requires a separate structural assignment. In HYPER, atomistic calculations provide the trapping energetics for each prescribed cluster size independently of the measured spectra [9, 11]. HYPER then calculates the D inventory per cluster during exposure and follows its evolution during heating. All parameters governing trapping, transport and surface reactions are fixed in the operation of HYPER. The only material quantities left free in the Bayesian inference are therefore the number densities of clusters.

For each specimen, all cluster sizes share a prescribed depth profile. The defect populations remain fixed during loading and heating while their D occupancies evolve. Broad, truncated log-normal priors are assigned to the number densities at 26 sizes, from monovacancies to clusters containing 53,767 vacancies. Before truncation, the prior medians are inversely proportional to cluster size. For Toyama, the nominal irradiation dose also sets an upper bound on the total vacancy density. For each proposed set, HYPER uses all 26 number densities together to calculate one TDS spectrum. The likelihood measures how closely the calculated D release rates agree with the measurements over the heating ramp. Updating the prior with this likelihood gives the joint posterior distribution of the 26 number densities. This joint analysis quantifies the uncertainty in each number density even when several cluster sizes contribute to the same TDS peak.

The residuals (measured minus calculated D release rates) in 10 K bins were modeled with independent Gaussian errors. To allow for additional D release from traps such as dislocations [42], the error model included a half-normal term below an empirical cutoff of 450 K.

The posterior distributions were estimated using Markov chain Monte Carlo (MCMC) sampling with four chains.

# 3. Benchmark against D release from W at three irradiation doses

## 3.1. Void size distributions and initial D depth profiles

The data reported by Zibrov served as a benchmark for HYPER. Zibrov irradiated recrystallized W with 20 MeV W ions at 1350 K [15]. For specimens irradiated to peak damage doses of 0.1, 0.5 and 2.3 displacements per atom (dpa), the authors measured the D concentration as a function of depth by nuclear reaction analysis (NRA) after D plasma exposure. The NRA analysis used the measured reaction cross sections of Wielunska [43]. Zibrov then measured the D release rate by TDS during heating and determined the void size distribution and total void number density by transmission electron microscopy (TEM) after TDS. In HYPER, the post-TDS TEM distributions were used as the initial void populations, assuming that they were representative of the populations before the TDS ramp. The background-corrected NRA profiles were prescribed as the initial D depth distribution for simulation. The comparison therefore evaluates D release from prescribed void populations and initial D profiles.

Tables 2 and 4 list the void counts and total number densities used in the simulations. All void sizes shared a common logistic depth profile at each dose, with half-density depths of 1.95, 2.05 and 2.50 µm for 0.1, 0.5 and 2.3 dpa, respectively.

The background-corrected NRA profiles measured after D plasma exposure (Table 3) supplied the initial D inventories. At each depth, D was initially distributed among the prescribed void sizes using a common $D_2$ fugacity at 300 K. Equations (4a)-(4d) determined the partition between adsorbed D and core $D_2$ within each void. Then HYPER conducted a simulation of TDS up to 1000 K at 0.05 K $s^{-1}$.

## 3.2. Measured and calculated D release during heating

Table 4 summarizes the void populations and TDS peak temperatures measured by Zibrov et al. With increasing dose, the mean void diameter increases and the total void number density decreases. Both measured and calculated spectra shifted to higher temperatures with increasing dose, showing that HYPER can follow the observed dose dependence of the D release peak.

Figure 3 compares the D-atom release rates measured by Zibrov during heating with the HYPER predictions for each dose. All three calculations used the five single-H adsorption energies for the WS squares and the H-H repulsion coefficient from Hou in Eqs. (2a) and (2b). The H-H repulsion increases with the increasing number of adsorbed D atoms in WS squares in vacancy clusters, so the adsorption energy for a given WS class can change during heating. The parameters in Eqs.

(2a) and (2b) were used without fitting to the TDS data. Figure 3 shows the calculated release rates without rescaling the amplitudes or shifting the temperatures.

Overall, the calculated spectra showed reasonable agreement with the measured spectra, although differences remained in the peak heights and spectral shapes. The calculated peak release rates were higher than the measured values at all three doses, as shown in Figure 3. The initial D inventory in HYPER comes from an NRA depth profile measured beneath a 1 mm × 1 mm beam spot, whereas TDS measures release from the whole specimen [15]. Differences in spatial sampling and uncertainties in measurement sensitivity may contribute to the discrepancies between the calculated and measured peak heights.

Above 800 K, the calculated D-atom release rates were generally lower than the measured rates at all three doses. D retained in small vacancy clusters below the TEM detection limit could contribute to the high-temperature release.

## 3.3. Redistribution of D between the void wall and core

The TDS signal combines D released from different states. Figure 4 shows how the calculated D inventory in each state changes as the 0.1 dpa specimen is heated through the D release peak. In the calculated state at the onset of heating, 76% of the retained D atoms were present as $D_2$ in the vacancy-cluster cores and 24% were adsorbed on the inner walls. The (12) and (22) WS squares held 14% and 10% of the initial inventory, respectively. The calculated abundances of D in TISs and D on the specimen surfaces were less than 0.01%.

At the calculated release maximum around 560 K, the void cores retained about 24% of the initial D inventory and the inner walls retained about 20%. By 650 K the cores were nearly empty, while 13% of the initial D remained adsorbed, mainly on (12) and (22) squares. Thus, most of the net decrease in the calculated total D inventory up to the peak temperature occurred in the core population. Adsorbed D persisted on the walls as the release rate declined.

The inventory curves in Fig. 4 describe how much D remains in each state. A D atom leaving a WS square can return to a vacancy cluster, or be trapped again by another vacancy cluster, before reaching a specimen surface. Consequently, the changes in Figure 4 identify when each population is depleted, while TDS measures only the combined release from the specimen.

Note that the trends in D inventory estimated by HYPER for the 0.5 and 2.3 dpa specimens were similar to those for the 0.1 dpa specimen, consistent with the similar D release spectra of these specimens.

# 4. Estimation of vacancy-cluster number densities from irradiation experiments

## 4.1. Irradiation conditions and choice of TDS signal

The four pure-W datasets cover Fe-ion-irradiated specimens from Hatano and Kobayashi, electron-irradiated W from Toyama, and W-ion-irradiated W from Shen [5, 6, 44, 45]. Table 5 lists the irradiation, D exposure and TDS conditions. The Bayesian inference used total measured spectra for Hatano and Shen. For Toyama and Kobayashi, the D release spectra from unirradiated specimens were subtracted from those of irradiated specimens for the Bayesian inference. For Toyama, the time integrals of the digitized release rates differed from the reported D inventories [44]. The irradiated (SR5) and unirradiated (SR2) spectra were therefore rescaled separately to match the reported D/W atomic ratios of 60 and 8 appm, respectively, before SR2 was subtracted from SR5. These difference spectra were used to estimate the contribution of irradiation-induced defects to D release.

For each specimen, the same depth profile was assumed for all vacancy-cluster sizes. Each profile was normalized to its maximum before spatial discretization. The number densities of the individual cluster sizes were jointly estimated while keeping the depth profile fixed. HYPER followed D exposure and TDS using the same trapping and transport parameters. All four calculations started with zero D inventory and used only TDS data in the likelihood. For the Fe- and W-ion-irradiated specimens, SRIM damage profiles [46, 47] were used to approximate the depth distributions of surviving vacancy clusters. A uniform depth profile was assumed for the electron-irradiated specimen. For Hatano, the calculation assumed 90 days of storage in vacuum at 300 K after cooling, based on the reported interval between NRA and TDS [6]. For Kobayashi, the $D_2$ pressure was assumed to remain at 80 kPa throughout the thermal cycles, including cooling and room-temperature intervals. For Shen, half the incident D flux was assumed to enter the W, consistent with the reflection coefficient of 0.5 used by Pečovnik et al. [48] at a similar ion energy.

## 4.2. TDS spectra and candidate vacancy populations

Figure 5 compares the measured TDS spectra with the HYPER calculations for the four specimens. Each retained posterior sample contains one set of 26 number densities and gives one calculated spectrum. At each measured temperature, the solid curve and shaded band show the median and central 95% credible interval of the D release rates across these spectra. HYPER reproduces the main release features of the four spectra, although differences in peak position and spectral shape remain. These differences may arise from uncertainties in the exposure histories and from trapping processes not included in HYPER, such as trapping at dislocations and dislocation loops [42].

Different combinations of vacancy-cluster number densities can give similar TDS spectra. The same posterior samples as in Fig. 5 were used to assess how well the measured spectrum constrains the number density of each cluster size. For each cluster size, the number density was extracted from every retained sample. The blue circle and vertical bar in Fig. 6 show the median and central 95% credible interval of these values. The number densities of the other 25 sizes varied from sample to sample. Because the median was calculated separately for each size, the 26 medians do not necessarily form a set of densities that HYPER used in any single calculation. A spectrum calculated from these medians can therefore differ from the solid curve in Fig. 5.

For each specimen, the spectrum calculated from one selected posterior sample closely matched the solid curve in Fig. 5. The orange diamonds in Fig. 6 show the 26 number densities used together in this calculation. Since the calculated TDS spectrum depends on the number densities of all cluster sizes, the number density of a particular cluster size can differ considerably from its median value, depending on the number densities of the other cluster sizes. Even with such differences, the resulting TDS spectrum can remain close to the solid curve in Fig. 5. The credible intervals indicate the uncertainty in the number density of each cluster size under the assumed model and experimental conditions, while the orange diamonds illustrate one possible combination of these number densities. The assumed cluster geometry determines the number of WS squares in each class and may affect the inferred size distribution.

For Hatano, the analysis based on the cluster geometries in Section 2.2 suggests a relatively abundant population of clusters containing around ten vacancies, with a number density of the order of $10^{24}$ $m^{-3}$. For the electron-irradiated specimen of Toyama, relatively high densities of monovacancies and small vacancy clusters remain compatible with the spectrum. These results are qualitatively consistent with the different defect production mechanisms: electron irradiation primarily produces isolated point defects, whereas ion-induced displacement cascades can directly produce vacancy clusters [49, 50]. Subsequent thermal evolution must also be considered, particularly for Toyama, whose specimen underwent prolonged D exposure at 573 K and for which vacancy clusters were detected by positron annihilation spectroscopy [44].

For Kobayashi, a broad range of cluster size distributions reproduces the main desorption peak. The specimen was exposed to $D_2$ gas during repeated heating and cooling up to 873 K (Table 5). The weak low-temperature signal in the difference spectrum may reflect D loss from weak traps during the high-temperature stages of gas exposure.

For Shen, D was introduced by plasma exposure at 370 K, and the measured spectrum exhibits two release peaks. The 26 number densities were compared within each posterior sample. $V_{60}$ had the highest number density in approximately half of the retained posterior samples. The 95% credible interval for this number density was broad.

For the cluster geometries assumed in Section 2.2, the 95% credible interval for the number density of nine-vacancy clusters was narrower for Hatano than for Kobayashi (Fig. 6). The two Fe-ion-irradiated specimens differed in irradiation conditions, D exposure temperature and thermal history (Table 5).

## 5. Conclusions and future work

The HYPER (Hydrogen Penetration Evaluation Resolver) model proposed in this study couples hydrogen isotope transport in irradiated tungsten with trapping at monovacancies and vacancy clusters of different sizes. Its explicit treatment of the H populations on individual Wigner-Seitz (WS) square classes and of molecular $H_2$ in cluster cores allows changes in retained hydrogen to be interpreted in terms of distinct adsorption and molecular states. The description accounts for class-dependent adsorption energies, H-H repulsion, configurational entropy and internal chemical equilibrium among these states. With measured void populations and post-exposure D depth profiles as inputs, the model reproduced the main features of the measured TDS spectra under the conditions examined.

Bayesian inference using four literature datasets yielded number density estimates and 95% credible intervals for each of the 26 prescribed cluster sizes. Under the assumed cluster geometries, the analysis indicated a high number density of clusters containing about ten vacancies in the Hatano specimen. For Kobayashi, a range of size distributions reproduced the main desorption peak.

Further work should examine how D exposure conditions affect the information on defect populations obtained from TDS, extend the experimental dataset, and combine HYPER with cluster dynamics [51] to relate vacancy-cluster populations across irradiation conditions. Combining hydrogen isotope measurements with independent defect characterization and models of defect formation and evolution could support more physically consistent assessments of the microstructural state of irradiated materials.

## Acknowledgements

This study was supported by JST (Moonshot R&D Program), Japan, Grant Number JPMJMS24A3 for the simulation parameter settings and validation. This study was also supported by NIFS Collaboration Research program (NIFS25KFFT002).

The authors used Codex (OpenAI) to operate HYPER, and ChatGPT (OpenAI) to assist with manuscript preparation and revision.

# Figure and Table captions

Table 1. Monovacancy detrapping barriers $B_m$ [eV] used in Eq. (6f) before adjustment of the TIS reference energy [9, 33]. The integer m is the number of H atoms in the monovacancy immediately before detrapping.

Table 2. Number of voids observed at each irradiation dose, by midpoint diameter of the 0.5 nm TEM histogram intervals. The entries were digitized from Zibrov et al. [15, Fig. 1].

Table 3. D concentration [at.%] at selected depths after D plasma exposure, digitized from the NRA profiles in Ref. [15, Fig. 4]. For each dose, the lowest concentration in the full profile was subtracted as a depth-independent baseline. The values in Table 3 and the full profiles used in HYPER are concentrations after this correction.

Table 4. Mean void diameter and total void number density measured by TEM after TDS, and approximate temperature of maximum D release during TDS of D-exposed, W-ion-irradiated W. Measured peak temperatures were read from the spectra of Zibrov et al. [15, Fig. 7]. Calculated peak temperatures were obtained from the HYPER spectra in Figure 3.

Table 5. Damage, D exposure and TDS conditions for the four pure-W specimens. Figure numbers in the last column refer to the original studies.

Figure 1. (a) Wigner-Seitz cell of body-centered cubic W. The highlighted face is a WS square. (b) W atoms (filled circles) and vacant W lattice sites (open circles) surrounding a WS square. The first digit gives the number of vacant W lattice sites among the two sites above and below the WS square. The second digit gives the number of vacant W lattice sites among the four surrounding in-plane sites.

Figure 2. Schematic energy diagram for H transfer between a TIS and a WS adsorption state. The capture barrier is $E_{\mathrm{m}}$. The detrapping barrier is $E_{\mathrm{m}} + \Delta G_{\mathrm{bind},g,i}$. The TIS line gives the standard chemical potential $\mu_0(T)$. The WS energy level is $E_{\mathrm{ads},g,i}$ at the specified adsorbed H surface

density. Equations (3a) and (4c) give the chemical potentials at the actual site occupancies. The energy zero is half the energy of an isolated $H_2$ molecule. The vertical scale is schematic.

Figure 3. D-atom release rate as a function of temperature for W irradiated with the damage levels of 0.1, 0.5 and 2.3 dpa and exposed to D plasma. Points show the measurements of Zibrov et al. [15, Fig. 7]. Curves are HYPER release predictions using the measured post-TDS TEM void populations and the background-corrected post-exposure NRA D profiles as inputs. The vertical-axis scales differ among panels.

Figure 4. Calculated D inventories in the 0.1 dpa specimen as functions of temperature. (a) D in the cores and on the WS squares of vacancy clusters, at lattice TISs and on the specimen surfaces. (b) D adsorbed on each class of WS square. All values are percentages of the total number of D atoms retained at the onset of heating. Each core $D_2$ molecule contributes two atoms.

Figure 5. Experimental TDS data (points) and HYPER spectra for the four specimens. Each set of vacancy-cluster number densities sampled from the posterior gives one HYPER spectrum. At each temperature, the solid curve shows the median D release rate across these spectra, and the shaded band spans the 2.5th to 97.5th percentiles. The Hatano and Shen data show total D release. For Toyama and Kobayashi, the points show the difference spectra described in Section 4.1. Panel (d) shows the W_D data of Shen et al. [45, Fig. 2(a,b)].

Figure 6. Vacancy-cluster number densities estimated from the same posterior samples used to calculate the TDS spectra in Fig. 5. For each of the 26 prescribed cluster sizes, the blue circle shows the median number density and the bar spans the 2.5th to 97.5th percentiles. Dotted gray bars indicate provisional intervals for which estimates of either endpoint differed by more than a factor of approximately 3.2 across MCMC chains or between the two halves of the retained samples. The orange diamonds in each panel show all 26 densities from one posterior sample. Among samples with all 26 densities within their respective intervals, the selected sample gave the smallest root-mean-square difference between its spectrum and the solid curve in Fig. 5 across all 10 K bins.

Table 1 M.I. Kobayashi et al.

| $m$ | $B_m$ [eV] | $m$ | $B_m$ [eV] |
| --- | --- | --- | --- |
| 1 | 1.568 | 7 | 0.520 |
| 2 | 1.550 | 8 | 0.600 |
| 3 | 1.330 | 9 | 0.350 |
| 4 | 1.270 | 10 | 0.620 |
| 5 | 1.170 | 11 | 0.400 |
| 6 | 0.930 | 12 | 0.570 |

Table 2 M.I. Kobayashi et al.

| Diameter [nm] | 0.1 dpa | 0.5 dpa | 2.3 dpa |
|---|---|---|---|
| 1.75 | 1 | 0 | 0 |
| 2.25 | 1 | 0 | 0 |
| 2.75 | 41 | 0 | 0 |
| 3.25 | 16 | 1 | 0 |
| 3.75 | 25 | 1 | 0 |
| 4.25 | 18 | 1 | 2 |
| 4.75 | 26 | 5 | 2 |
| 5.25 | 14 | 5 | 0 |
| 5.75 | 13 | 6 | 1 |
| 6.25 | 6 | 10 | 5 |
| 6.75 | 1 | 14 | 6 |
| 7.25 | 1 | 15 | 10 |
| 7.75 | 0 | 18 | 10 |
| 8.25 | 0 | 8 | 12 |
| 8.75 | 0 | 6 | 8 |
| 9.25 | 0 | 1 | 3 |
| 9.75 | 0 | 1 | 1 |
| 10.25 | 0 | 0 | 3 |
| 10.75 | 0 | 0 | 0 |
| 11.25 | 0 | 0 | 1 |
| 11.75 | 0 | 0 | 2 |
| Total | 163 | 92 | 66 |

Table 3 M.I. Kobayashi et al.

| Depth [μm] | 0.1 dpa | 0.5 dpa | 2.3 dpa |
| --- | --- | --- | --- |
| 0.048 | 0.27 | 0.85 | 1.7 |
| 0.25 | 0.33 | 1.2 | 1.7 |
| 1.3 | 0.33 | 1.2 | 1.3 |
| 1.6 | 0.15 | 0.59 | 0.95 |
| 2.1 | 0.088 | 0.51 | 0.85 |
| 3.0 | 0 | 0 | 0 |

Table 4 M.I. Kobayashi et al.

| Dose [dpa] | Mean diameter [nm] | Void number density [$m^{-3}$] | Measured peak [K] | HYPER peak [K] |
| --- | --- | --- | --- | --- |
| 0.1 | 4.0 | $3.3 \times 10^{22}$ | 538 | 563 |
| 0.5 | 7.0 | $2.1 \times 10^{22}$ | 583 | 585 |
| 2.3 | 7.9 | $1.7 \times 10^{22}$ | 593 | 598 |

Table 5 M.I. Kobayashi et al.

| Study | Damage conditions | D exposure conditions | TDS conditions | Source spectrum, sample ID |
| --- | --- | --- | --- | --- |
| Hatano et al. [6] | 6.4 MeV Fe ions, peak dose 0.5 dpa, 1073 K | $D_2$ gas, 100 kPa, 673 K, 10 h | 0.5 K/s to 1273 K | Fig. 3, pure W |
| Toyama et al. [44] | 8.5 MeV electrons, about $10^{-3}$ dpa, about 373 K | $D_2$ gas, about 100 kPa, 573 K, 100 h | 10 K/min | Fig. 3, SR5 (irradiated) and SR2 (unirradiated) |
| Kobayashi et al. [5] | 6.4 MeV $Fe^{2+}$ ions, 0.3 dpa, room temperature | $D_2$ gas, 80 kPa, cycling between room temperature and 873 K, about 20 h in total at 873 K | 10 K/min to 1273 K, then 30 min at 1273 K | Fig. 2(b), Fe-irradiated and unirradiated W |
| Shen et al. [45] | 20.3 MeV $W^{6+}$ ions, peak dose 0.23 dpa, room temperature | D plasma, 5 eV per D, 370 K, about $2.1 \times 10^{25}$ $m^{-2}$ for 96 h | 3 K/min to 1000 K | Fig. 2(a,b), W_D, total D flux |

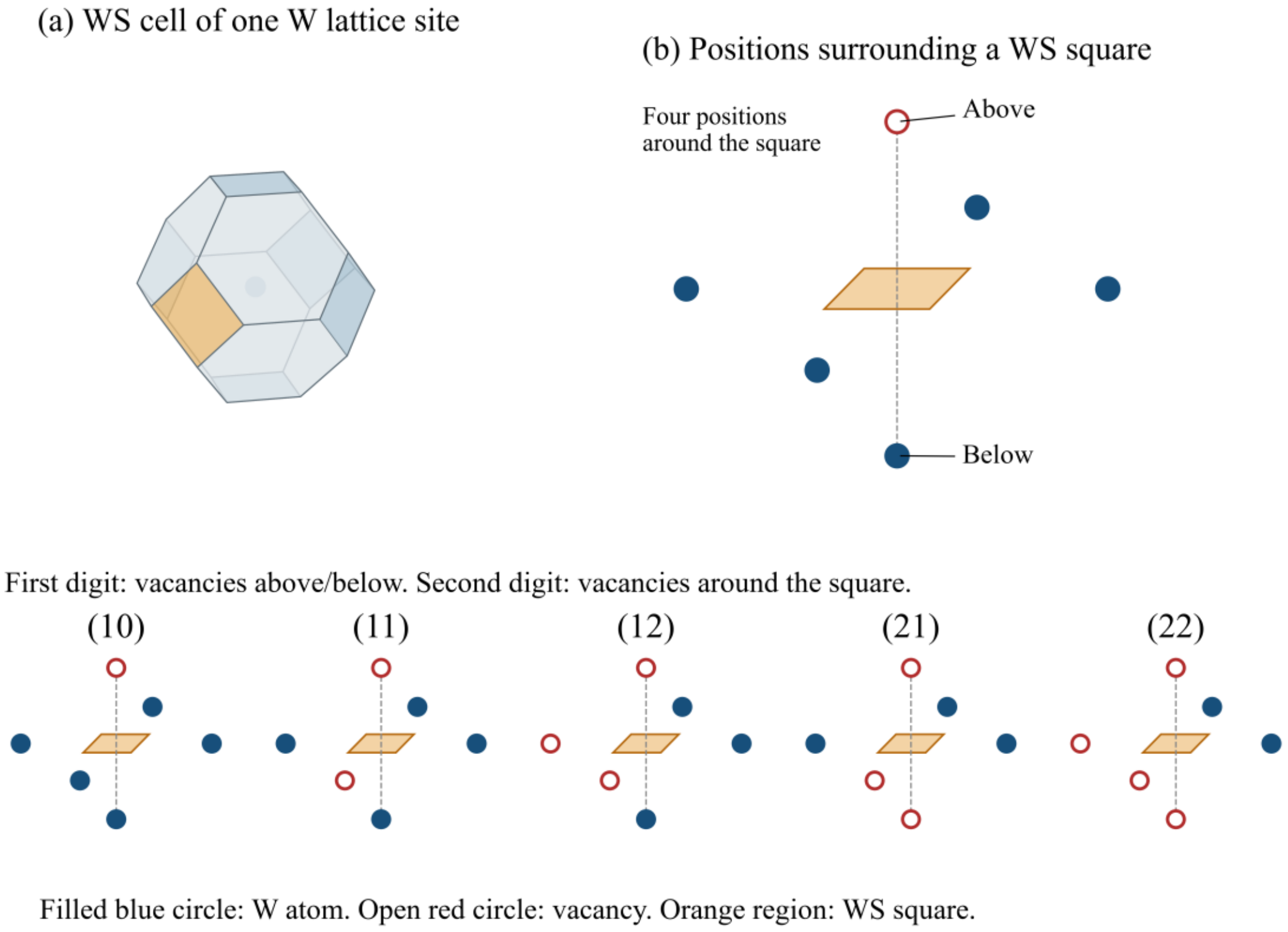

Figure 1 M.I. Kobayashi et al.

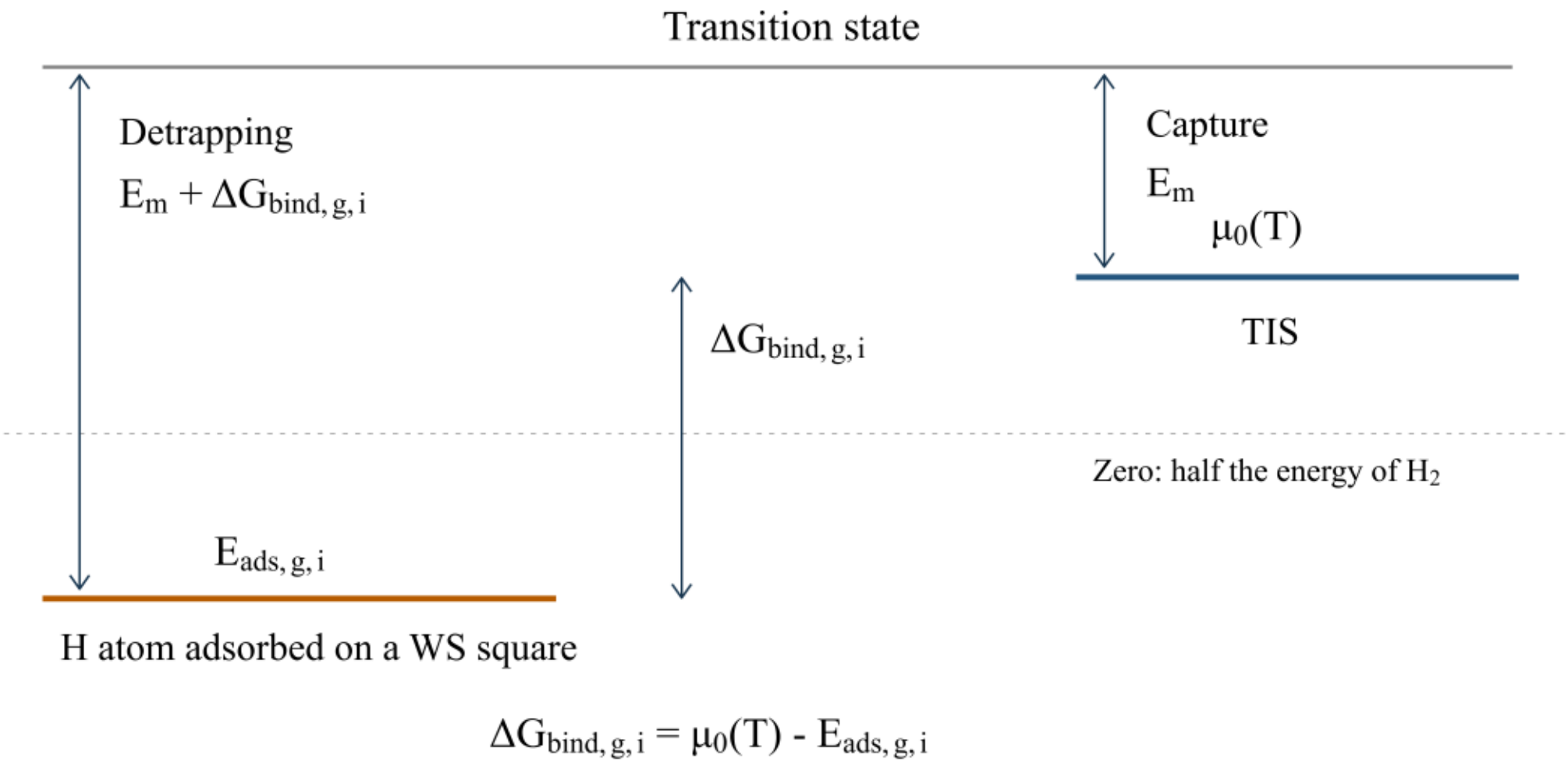

Figure 2 M.I. Kobayashi et al.

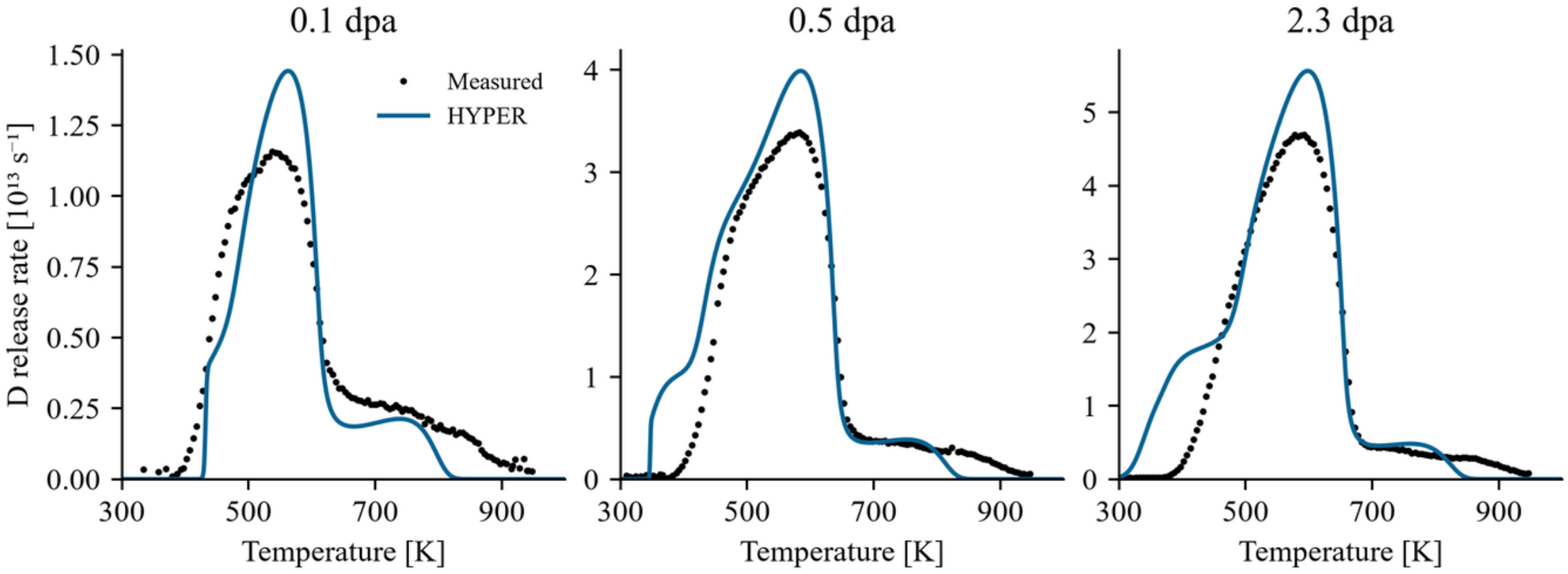

Figure 3 M.I. Kobayashi et al.

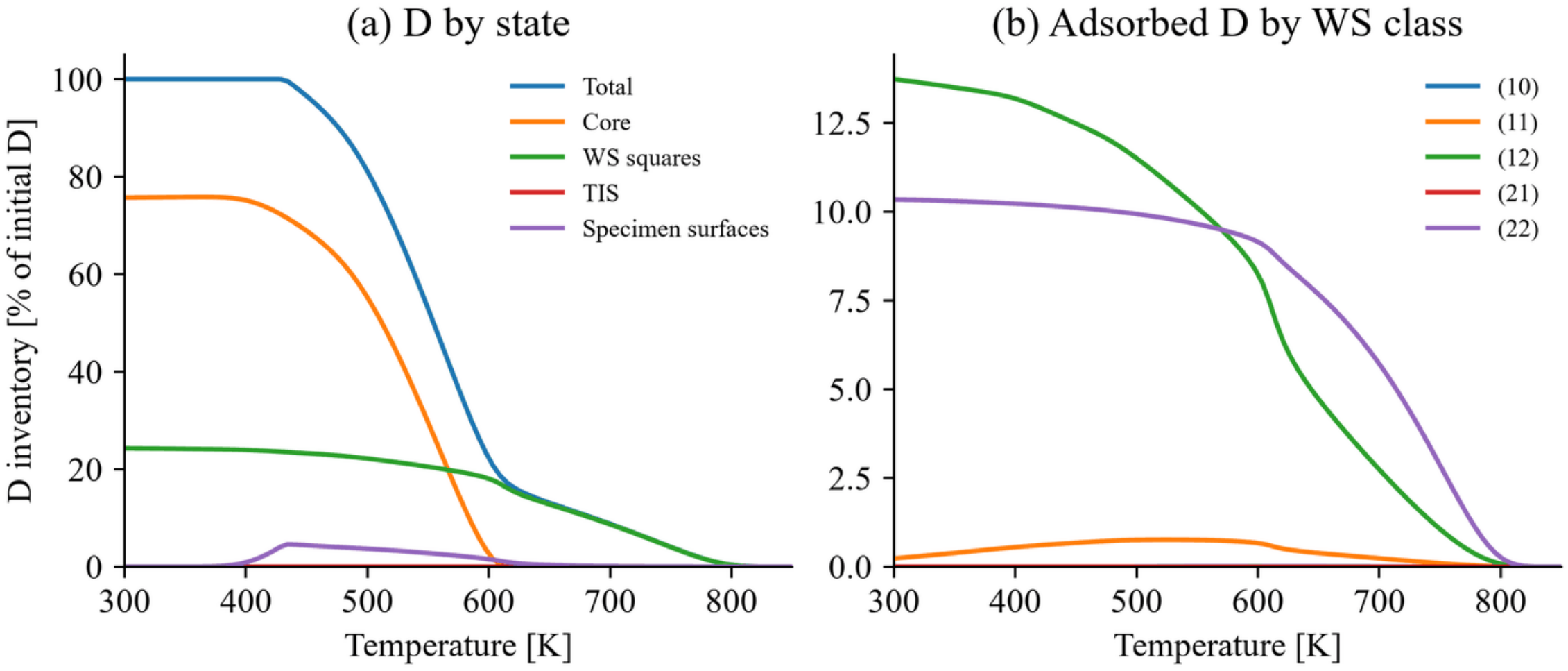

Figure 4 M.I. Kobayashi et al.

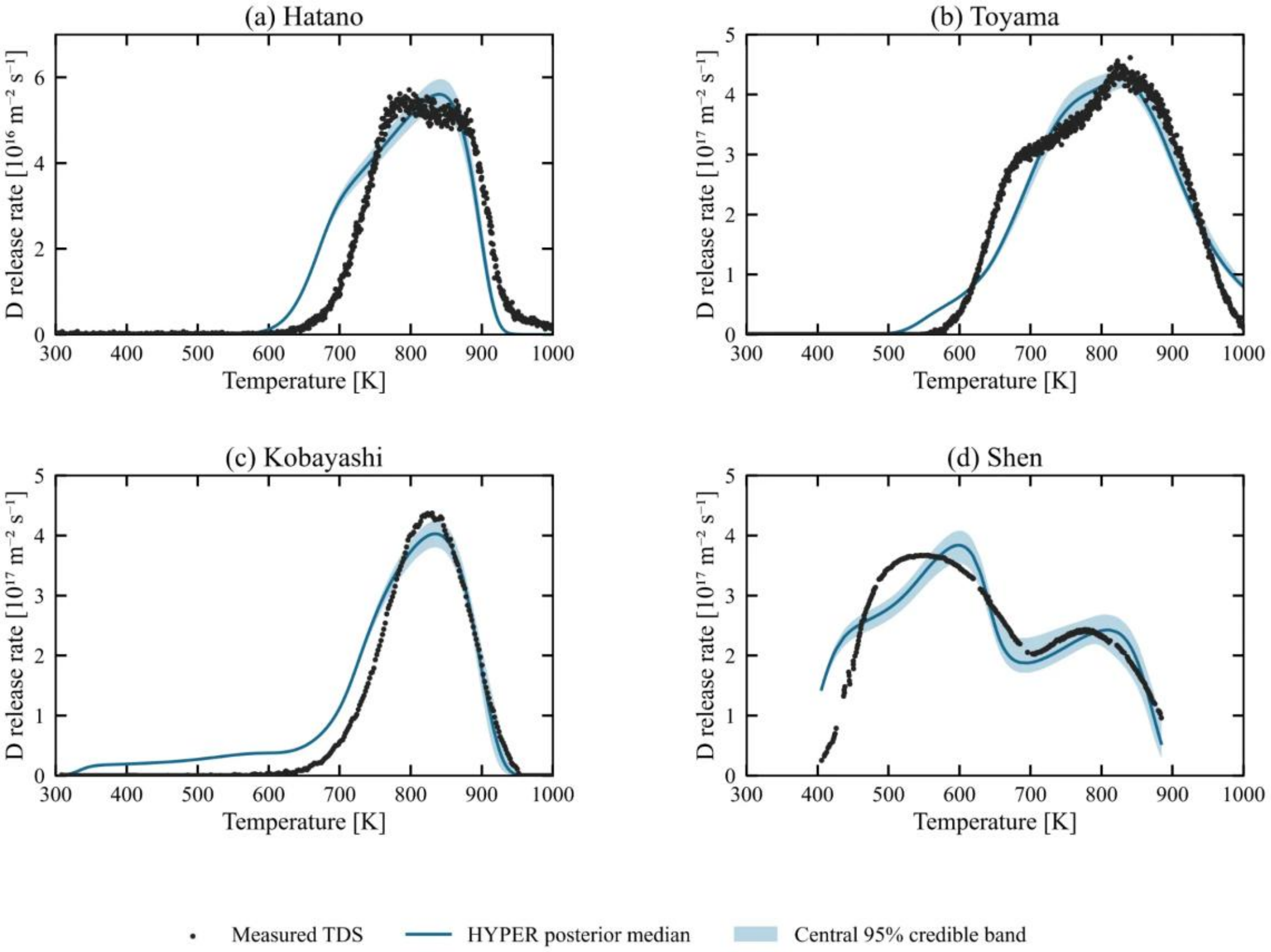

Figure 5 M.I. Kobayashi et al.

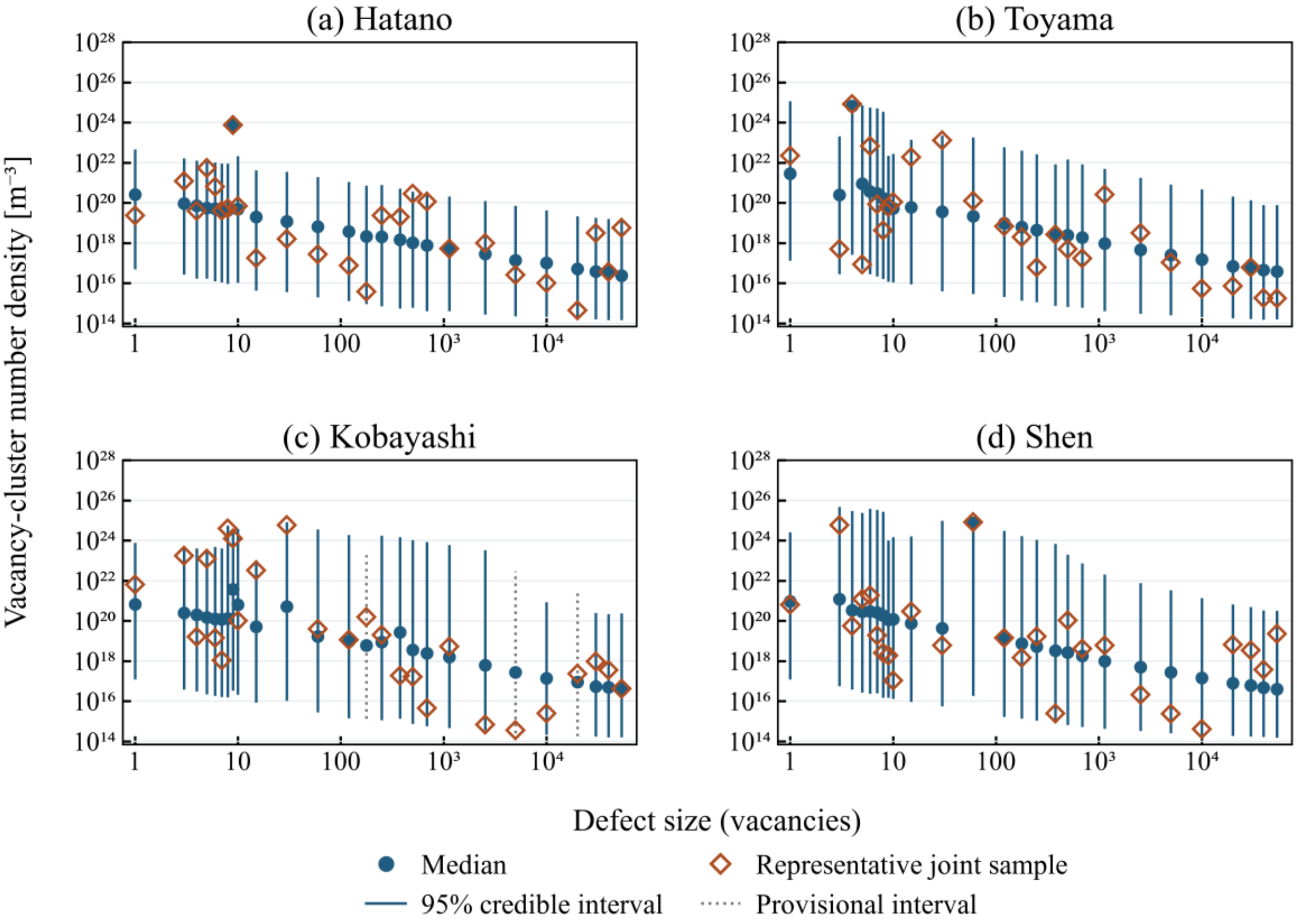

Figure 6 M.I. Kobayashi et al.